\documentclass[11pt,a4paper]{article} 

\usepackage{anysize}
\usepackage[format = hang]{caption}
\usepackage{amsmath,amsthm,verbatim,amssymb,amsfonts,amscd, graphicx}
\usepackage{graphics,natbib}
\usepackage{titlesec,footmisc}
\usepackage{hyperref} 

\usepackage{listings}
\usepackage{booktabs} 

\theoremstyle{plain}
\newtheorem{theorem}{Theorem}
\newtheorem{remark}{Remark}

\newtheorem{example}{Example}[section]
\theoremstyle{definition}

\def\tr{{\rm t}}
\def\midd{\,|\,}
\def\pr{{\rm pr}}
\def\dd{{\rm d}}
\def\hatt{\widehat}
\def\arr{\rightarrow}
\def\N{{\rm N}}
\def\half{\hbox{$1\over 2$}}

\def\beq{\begin{eqnarray}}
\def\eeq{\end{eqnarray}}

\def\beqn{\begin{eqnarray*}}  
\def\eeqn{\end{eqnarray*}}

\def\lf{{\rm lf}}
\def\He{{\rm He}}
\def\ols{{\rm ols}}
\def\real{$\rm I\!R$}

\def\dd{{\rm d}}
\def\N{{\rm N}}

\def\pr{{\rm pr}}

\def\KL{{\rm KL}}

\def\arr{\rightarrow}
\def\hatt{\widehat}
\def\tilda{\widetilde}
\def\sumin{\sum_{i=1}^n}

\def\half{\hbox{$1\over2$}}

\def\quart{\hbox{$1\over4$}}

\def\rootn{\sqrt{n}}

\def\midd{\,|\,}
\def\tr{{\rm t}}
\def\dell{\partial}

\def\KL{{\rm KL}}

\def\true{{\rm true}}

\def\Tr{{\rm Tr}}

\def\cc{{\rm cc}}

\def\newsquare{{\ \vrule height0.5em width0.5em depth-0.0em}}

\def\wide{{\rm wide}}

\titleformat{\section}{\normalfont\large\sc\centering}{\thesection}{1em}{}
\titleformat{\subsection}[runin]{\normalfont\large\bfseries}{\thesubsection}{1em}{}
\numberwithin{equation}{section} 
\renewenvironment{abstract}
               {\list{}{\rightmargin\leftmargin}%
                \item[\text{\hspace{10mm}\sc Abstract.}]\relax}
               {\endlist}

\begin{document}

\def\heute{December 2026} 

\begingroup
\begin{centering} 
\Large{\bf Minimum Dispair for Maximum Despair: \\ 
    Minimum Disparity Statistics} \\[0.8em]
\large{\bf Nils Lid Hjort} \\[0.3em] 
\small {\sc Department of Mathematics, University of Oslo} \\[0.3em]
\small {\sc {\heute}}\par
\end{centering}
\endgroup


\begin{abstract}
\small{Statisticians love parametric models for their inferences,
but risk being in maximum despair when the models are not
correct, often needing to worry specifically about robustness issues;
a few outliers may cause havoc to direct likelihood methods. 
In this paper I work with minimum dispair estimators,
to alleviate such despair, constructed via discrepancy measures,
able to dispair candidate densities from each other,
based on data. With the $g$ an underlying data generating function,
to be approximated with some parametric $f_\theta$, 
a class of {\it dispair measures}  
[third-person singular simple present dispairs, 
present participle dispairing, simple past and past participle 
dispaired); (transitive) to separate (e.g.~a pair)] 
take the form
$d(g,f_\theta)=\int B(g/f_\theta)f_\theta\,\dd y$,
with $B(\rho)$ being smooth, strictly convex, and with $B(1)=0$.
Computing an initial $\tilda g(y)$ from the data, the proposed
estimation method is to minimise $d(\tilda g,f_\theta)$.
\citet{Beran77} employed such a scheme,
using the nonparametric kernel density estimator for $\tilda g$
and then the Hellinger distance, which corresponds to
$B(\rho)=1-\rho^{1/2}$ in the above formulation. Extensions
and generalisations have been tended to in 
\citet{BasuLindsay94}, \citet{KBasu15} and other literature.
The central idea of the present paper is to rather choose
$\tilda g(y)=f(y,\tilda\theta,\tilda\gamma)$ as fitted
from a wider parametric class, rather than being fully nonparametric
for this component for the minimum dispair construction. 
Under regularity conditions, the resulting minimum dispair estimators
are shown to be fully efficient under model conditions, 
but being considerably more robustness when the parametric model
fails. The methods are generalised to regression setups,
and test statistics are constructed to assess the distance
from the candidate model to the chosen grander model. 

\noindent
{\it Key words:}
enveloping model, 
minimum dispair,
maximal despair, 
minimum Hellinger estimator, 
ratio adjustment function, 
robust parametrics 
}
\end{abstract}


\begin{center}
\fbox{%
\parbox{0.75\textwidth}{%
    The author has not used any AI for this work, neither for
    the mathematics, statistics, probability,
    or generating of ideas, nor, in particular, 
    for the actual writing of words, sentences, paragraphs. 
    Vivat Homo sapiens. 
  } %
}
\end{center} 

\section{Introduction: minimum disparity estimators}
\label{section:intro} 

The robust estimation methods developed and worked with 
in this article work also for general parametric regression 
models, as will be seen in Section \ref{section:regression},
but it is convenient to start our exposition 
in the setting of i.i.d.~data. 
So suppose $Y_1,Y_2,\ldots$ are independent observations
from some data generating density $g$, and that 
a parametric model is suggested, $f_\theta(y)=f(y,\theta)$,
with parameter vector $\theta\in\Theta$, 
an appropriate subset of some Eucledian $\real^p$. 
We shall take the parametric family to be smooth
enough in its parameters to have two continuous
derivatives, and that the support does not depend
on the parameters. In particular, the $p\times1$ 
score function and $p\times p$ information function exist, 
$$u(y,\theta)=u_\theta(y)={\dell\log f(y,\theta)\over \dell\theta}
   \quad {\rm and} \quad 
  i(y,\theta)=i_\theta(y)
   ={\dell^2\log f(y,\theta)\over \dell\theta\dell\theta^\tr}. $$
We also assume that the Fisher informatin matrix  
$$J(\theta)=\int f_\theta u_\theta u_\theta^\tr\,\dd y
   =-\int f_\theta i_\theta\,\dd y $$
is everywhere finite and positive definite.

Consider the class of distances, or directed divergences, 
from one density $g$ to a parametric approximation 
$f_\theta$, of the form
\beq
\label{eq:generald}
d(g,f_\theta)=\int B\Bigl({g\over f_\theta}\Bigr)f_\theta\,\dd y, 
\eeq 
where $B(\rho)$ is smooth, strictly convex, and with $B(1)=0$. 
From the Jensen inequality, the distance is nonnegative
and zero only when the two are equal. 
This suggests defining an estimator $\hatt\theta$,
based on the data points $y_1,\ldots,y_n$, 
which minimises 
\beq 
\label{eq:basicgeneral}
d(\tilda g,f_\theta)=
   \int B\Bigl({\tilda g(y)\over f(y,\theta)}\Bigr)
   f(y,\theta)\,\dd y, 
\eeq 
where $\tilda g$ is a suitable estimate of the density $g$.

Considering e.g.~$B(\rho)=\rho\log\rho$, on sees that
the method amounts to maximising $\int \tilda g(y)f(y,\theta)\,\dd y$,
which with a classic nonparametric kernel density estimator
for the data, with small bandwidth,
is close to $n^{-1}\sumin \log f(y_i,\theta)$, i.e.~the
normalised log-likelihood function. In other words,
maximum likelihood (ML) estimation is close to
a particular version of the (\ref{eq:basicgeneral}) method.
The point is however to work with other $B(\cdot)$ functions,
leading to better robustness properties, as we shall
see below. A particularly attractive choice is
$B(\rho)=1-\rho^{1/2}$, where the (\ref{eq:basicgeneral})
scheme amounts to maximising the Hellinger score
\beqn
\He_n(\theta)=\int \{\tilda g(y)f(y,\theta)\}^{1/2}\,\dd y 
\eeqn 
for computing the $\hatt\theta$, based on an initial data-based
$\tilda g(y)$. 

Versions of such estimators have in fact 
been worked with earlier, by several authors, 
where the operating idea is to take $\tilda g$
to be the standard nonparametric kernel density
estimator. An early and important instance 
is \citet{Beran77}, who developed theory for 
the minimum Hellinger version of the scheme above, 
with certain restrictions on the kernel function
and sequence of bandwidhts. The main 
results are that such estimators often have good
robustness properties, while perhaps surprisingly 
retaining full asymptotic efficiency at the model 
itself. In other words, if the model holds true,
with $\theta_0$ denoting the true parameter, then 
\beq
\label{eq:atthemodel}
\rootn(\hatt\theta-\theta_0)
   \arr_d \N_p(0,J(\theta_0)^{-1}),
\eeq 
i.e.~the same as for the ML estimator. 
Later on several others have worked with 
extensions and modifications of this basic idea, 
including [xx find references, Lindsay, Markatou xx],
with clear general results reached by 
\citet{Basuetal11} and \citet{KBasu15}. 
These authors consistently take $\tilda g$ 
to be a kernel density estimator
and use the term {\it minimum disparity estimators}
for these schemes;
see Remark \ref{remark:remark1} of Section \ref{section:concluding}
for alternatives regarding the density estimator component. 

The main thrust of this article is however 
to follow the natural idea of minimising 
(\ref{eq:basicgeneral}), for estimating $\theta$, 
with ensuing inference, 
but using {\it a wider parametric model} 
to define the $\tilda g(y)$. Thus in more concrete
terms we would have $\tilda g(y)=g(y,\tilda\theta,\tilda\gamma)$,
using such a broader envelope model $g(y,\theta,\gamma)$,
with an additional $\gamma$ parameter, of dimension say $q$,
and typically using ML in this 
wider $(p+q)$-dimensional model. 
To make this operational we make sure 
that the $(\theta,\gamma)$ model is an extension 
of the model with $\theta$ alone, by securing
that $f(y,\theta)=g(y,\theta,\gamma_0)$ for 
a certain known value $\gamma=\gamma_0$. 
This then gives rise to the $\hatt\theta$ estimator
in the `home model', using (\ref{eq:basicgeneral}), 
i.e.~minimising 
\beq 
\label{eq:thisisit}
d(g(\cdot,\tilda\theta,\tilda\gamma),f_\theta)=
   \int B\Bigl({g(y,\tilda\theta,\tilda\gamma)\over f(y,\theta)}\Bigr)
   f(y,\theta)\,\dd y. 
\eeq 
We call the resulting estimators 
{\it minimum dispair estimators},
as the dispair distance from $\tilda g$ to 
$f_\theta$ is at that point as its smallest. 


Methods developed below are fairly generic and will
work well, across different specialisations, 
e.g.~when it comes to precisely which extended 
parametric constructions $g(y,\theta,\gamma)$ are 
put to work. The two-parameter gamma model, for instance, 
may of course be enveloped in say a four-parameter 
wider model in many ways, and our theory, developed
below, will apply to each of these. The same remark
applies to regression constructions, suitable
extensions of (\ref{eq:generald}--(\ref{eq:thisisit})
to setups involving covariates, 
developed in Section \ref{section:regression}. 
A concrete and general way of building such extended
models is as follows. Let $\psi_1,\psi_2,\ldots$
be a sequence of orthonormal and bounded functions 
on the unit interval, such as $\psi_j(u)=\sqrt{2}\cos(j\pi u)$, 
where $\int_0^1\psi_j^2\,\dd u=1$ and $\int_0^1\psi_j\psi_k\,\dd u=0$
for $j\not=k$. Then form 
\beq
\label{eq:orthogonal}
g_m(y,\theta,\gamma)
   =f(y,\theta)
   \exp\Bigl\{\sum_{j=1}^m \gamma_j\psi_j(F(y,\theta))\Bigr\}
   \Big/c_m(\gamma_1,\ldots,\gamma_m), 
\eeq 
with integration constant 
$c_m(\gamma_1,\ldots,\gamma_m)
   =\int\exp\{\sum_{j=1}^m \gamma_j\psi_j(u)\}\,\dd u$,
not depending on $\theta$. 
So, in particular, the estimator $\hatt\theta$ minimising
(\ref{eq:thisisit}), with ML for $g_m(y,\tilda\theta,\tilda\gamma)$, 
will work well, for each fixed $m$.  

\begin{figure}[h]
\centering
\includegraphics[scale=0.6]{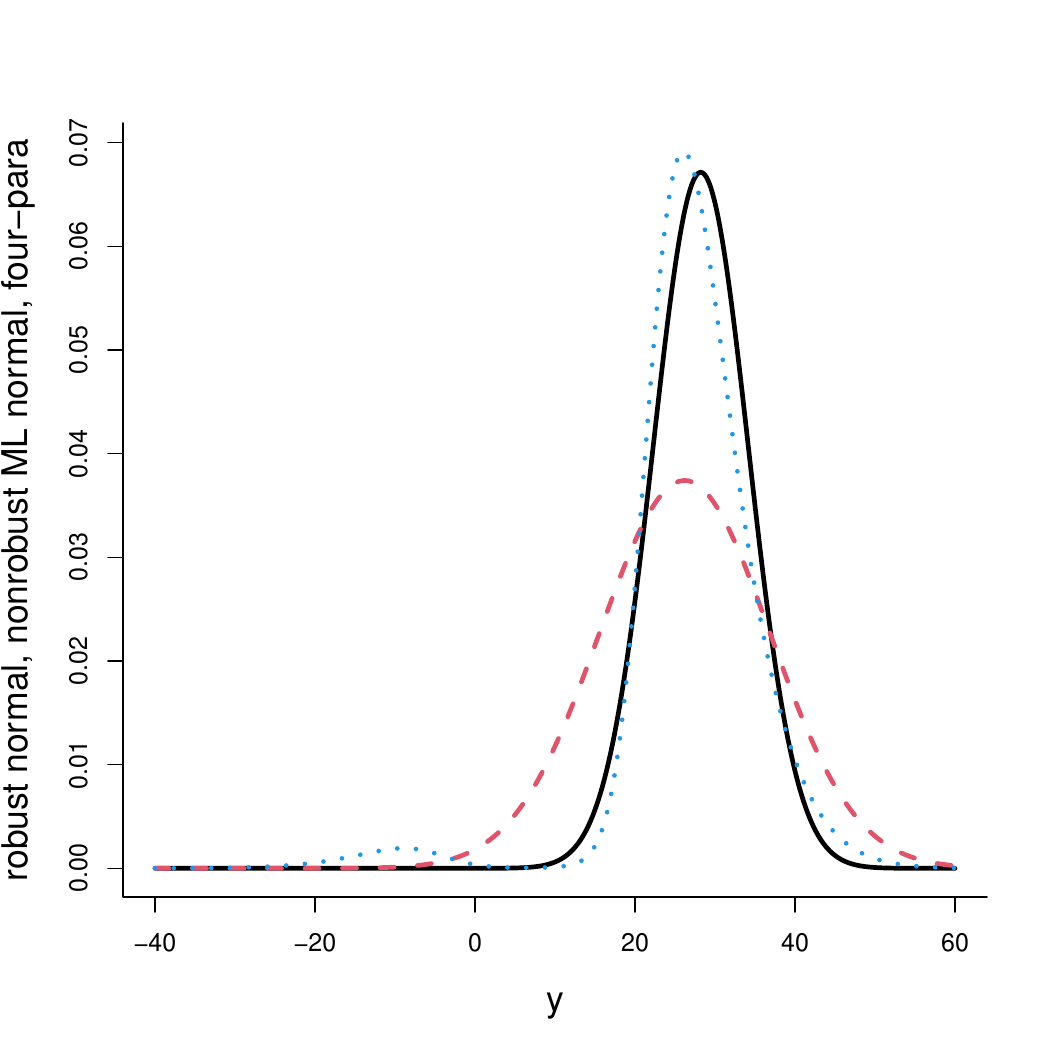}
\caption{Three fitted densities for the speed-of-light data: 
the direct, nonrobust normal, using ML (red, dashed); 
the four-parameter enveloping model, using ML (blue, dotted); 
and the minimum Hellinger estimated normal using 
(\ref{eq:basicgeneral}) (black, full).}
\label{figure:fig11}
\end{figure}

We demonstrate in Section \ref{section:biggerpara} 
that the basic estimation method of (\ref{eq:thisisit})
is large-sample efficient at the model, i.e.~that 
(\ref{eq:atthemodel}) holds. 
The remarkable aspect of this is that many choices of 
$B(\rho)$ secure robustness, and the typical 
robust estimation methods for parametric models 
entail a certain loss in precision under model 
conditions, as with M-estimators \citep{HuberRonchetti09},
the density power divergence methods of 
\citet*{BHHJ98}, \citet{JHHB01}, etc. Here we actually manage
to have both desiderata on board, robustness and 
efficiency at the model. This matches results from 
the minimum disparity literature pointed to earlier,
i.e.~for special versions of minimising 
(\ref{eq:basicgeneral}) with $\tilda g(y)$ the 
nonparametric kernel density estimator, whereas
our new minimum dispair methods employ 
wider-parametric envelope methods for that part. 

\smallskip
{\bf Application: The speed of light data.}
To illustrate the machinery we consider the speed-of-light
data of Newcomb, 1882, yielding $n=66$ measurements 
$y_1,\ldots,y_n$, which turn out to have two very clear 
outliers at $-44,-2$, with the rest of the data points
falling between 16 and 40 and exhibiting a normal shape.
In Figure \ref{figure:fig11}, the nonrobust and
unsatisfactory direct ML estimated normal is the 
red slanted curve; its mean is not right, but its primary
mistake is that the standard deviation is far too
big, influenced by the two outliers on the left. 
The blue dotted curve is the ML estimated density
in the enveloping four-parameter model, 
using (\ref{eq:orthogonal}) with $m=2$ extra 
parameters $\gamma_1,\gamma_2$ (and it retains 
a small bump for the outliers). This 
$g(y,\tilda\xi,\tilda\sigma,\tilda\gamma_1,\tilda\gamma_2)$
curve is then put to use in (\ref{eq:thisisit}),
for this illustration using the choice $B(\rho)=1-\sqrt{\rho}$
which corresponds to the Hellinger disparity. 
The result is a much better fitted normal, the black 
full curve, with estimates $(\hatt\xi,\hatt\sigma)$ 
coming very close to those attained by pushing out 
the two outliers. The minimum dispair method has however
worked here, robustly and efficiently, without
pretending to know that any of the observations are
outliers. \newsquare 

\smallskip 
The paper proceeds as follows.
Section \ref{section:raf} defines the ratio adjustment function
$A(\cdot)$ associated with the $B(\cdot)$, related to
the extent to which the minimum dispair estimators are robust. 
In Section \ref{section:biggerpara} the main theorems are
put up and defended. Methods and results are then lifted
from i.i.d.~to regression setups in Section \ref{section:regression}.
Some concluding remarks are put in Section \ref{section:concluding}. 


\section{The ratio adjustment function, and special cases} 
\label{section:raf}

There are many potentially fruitful $B(\rho)$ functions
to use in (\ref{eq:generald}--(\ref{eq:thisisit}),
and in this section we describe a few, along with comments. 

Note first that taking the minus derivative of (\ref{eq:generald}) 
leads to 
\beq
\label{eq:raf}
\int A\Bigl({g\over f_\theta}\Bigr)f_\theta u_\theta\,\dd y,
   \quad \hbox{with} \quad
  A(\rho)=\rho B'(\rho)-B(\rho). 
\eeq 
We call $A(\cdot)$ the {\it ratio adjustment function}, 
or RAF; it is related to but not identical to what 
\citet*{Basuetal11} call their {\it residual adjustment function}
for a class of minimum disparity estimators. 
We have $A'(\rho)=B''(\rho)$, so by convexity $A(\cdot)$
is an increasing function. The least false parameter 
$\theta_0'=T(g)$ which the minimum disparity estimator
is aiming at is the argmin of $d(g,f_\theta)$, and 
also a solution to $\int A(g/f_\theta)f_\theta u_\theta\,\dd y=0$. 

The minimum dispair estimator has a somewhat different
overall aim. The $\hatt\theta$ minimising (\ref{eq:thisisit})
is also a solution to  
\beq
\label{eq:Hntheta}
H_n(\theta)=\int A\Bigl({g(y,\tilda\theta,\tilda\gamma)
   \over f(y,\theta)}\Bigr)
   f(y,\theta)u(y,\theta)\,\dd y=0. 
\eeq
Here the ML estimators $(\tilda\theta,\tilda\gamma)$ 
tend to their appropriate least false limits, 
say $(\theta_\lf,\gamma_\lf)$, minimising the Kullback--Leibler
divergence from the true $g$ to the $(p+q)$-dimensional 
envelope model. The minimum dispair estimator aims for 
and will converge in probability to the least false 
parameter $\theta_0$ which minimises  
\beq
\label{eq:leastfalse}
d(g(\cdot,\theta_\lf,\gamma_\lf),f(\cdot,\theta))
=\int B\Bigl( {g(y,\theta_\lf,\gamma_\lf)\over f(y,\theta)} \Bigr)
   f(y,\theta)\,\dd y, 
\eeq
It is also a solution to 
\beqn
\int A\Bigl({g(y,\theta_\lf,\gamma_\lf)\over f(y,\theta)}\Bigr) 
   f(y,\theta)u(y,\theta)\,\dd y=0. 
\eeqn
We note that for the case of the home model being correct,
we have $\gamma=\gamma_0=\gamma_\lf$, so
\beqn
A(g(y,\theta,\gamma_0)/f(y,\theta))=A(1)
\eeqn
is constant for the value $\theta_0$, i.e.~$\hatt\theta$ really aims
at and is consistent for the correct $\theta_0$,
regardless of the $B(\cdot)$ function. 
When the home model does not hold, however, different
choices of $B(\cdot)$ give different values of the
least false $\theta_0$. 

Some cases of $B(\rho)$, and by implication of the 
RAF $A(\rho)$, are as follows. 

\begin{example}[Kullback--Leibler]
{{\rm 
Let $B(\rho)=\rho\log\rho$. This corresponds to 
the Kullback--Leibler divergence 
$\KL(g,f_\theta)=\int g\log(g/f_\theta)$, 
which again is associated with the ML method. 
Here the RAF is $A(\rho)=\rho$, and the estimator solves 
$H_n(\theta)=\int g(y,\tilda\theta,\tilda\gamma)u(y,\theta)\,\dd y=0$.
If the home model is good, then $\tilda\gamma$ will be close
to $\gamma_0$, and the estimation equation is close to
$\int f(y,\tilda\theta)u(y,\theta)\,\dd y=0$,
with solution close to the ML estimator for $\theta$. 
\newsquare}}
\end{example} 


\begin{example}[The other Kullback--Leibler]
{{\rm 
Let $B(\rho)=-\log\rho$. This is seen to yield 
the reciprocal Kullback--Leibler, 
$\KL(f_\theta,g)=\int f_\theta\log(f_\theta/g)\,\dd y$, 
with the estimator minimising
\beqn
\int f(y,\theta)\log{f(y,\theta)\over
     g(y,\tilda\theta,\tilda\gamma)}\,\dd y. 
\eeqn 
Also, $A(\rho)=\log\rho-1$. 
\newsquare }}
\end{example} 

\begin{example}[Hellinger]
{{\rm
As noted above, the choice $B(\rho)=1-\sqrt{\rho}$ corresponds
to minimum Hellinger distance, with the estimator $\hatt\theta$
maximising $\int \{\tilda g(y)f(y,\theta)\}^{1/2}\,\dd y$.
Here $A(\rho)=\half\rho^{1/2}-1$, and the minimum Hellinger
estimator can also be characterised as the solution to
\beqn
H_n(\theta)=\int
\Bigl[\half\Bigl\{ {g(y,\tilda\theta,\tilda\gamma)
    \over f(y,\theta)} \Bigr\}^{1/2}
   - 1\Bigr]
   f(y,\theta)u(y,\theta)\,\dd y
=\half \int g(y,\tilda\theta,\tilda\gamma)^{1/2}
   f(y,\theta)^{1/2}u(y,\theta)\,\dd y=0.    
\eeqn
Again, if the wider model parameter estimate $\tilda\gamma$
is close to $\gamma_0$, the $\hatt\theta$ will be close
to the ML estimator. 
\newsquare }}
\end{example} 

\begin{example}[H{\"o}lder]
{{\rm 
More generally, consider $B(\rho)=1-\rho^{1/p}$, 
for a suitable $p>1$. Then 
$d(g,f_\theta)=1-\int g^{1/p}f_\theta^{1/q}\,\dd y$,
with the H\"older cousin $q$ defined via $1/p+1/q=1$;
cf.~the H\"older inequality. 
The minimum dispair estimator minimises
\beqn
\int g(y,\tilda\theta,\tilda\gamma)^{1/p} f(y,\theta)^{1/q}\,\dd y. 
\eeqn 
Also, $A(\rho)=(1/q)\rho^{1/p}-1$, and the estimating equation becomes
\beqn
\int g(y,\tilda\theta,\tilda\gamma)^{1/p}
   f(y,\theta)^{1/q} u(y,\theta)\,\dd y=0,
\eeqn
in generalisation of the above for the Hellinger case. 
When $p\arr1$, then $1/p\arr1$ and $1/q\arr0$, and
the equation becomes $\int\tilda gu_\theta\,\dd y=0$,
which we recognise as defining the likelihood disparity
estimation method. \newsquare}}
\end{example} 

\begin{example}[Squared]
{{\rm
A rather simple choice fulfilling the demands is $B(\rho)=(\rho-1)^2$,
for which $A(\rho)=(\rho^2-1)$. This RAF deviates more quickly
from $A(1)$ when $\rho$ is some distance away, compared
to the almost-ML method which has $A(\rho)=\rho$.
This implies more danger, or even more danger, regarding
robustness. The Hellinger and H\"older choices have RAF
functions deviating far less drastically from their values at 1,
which is connected to better robustness.
\newsquare }}
\end{example}

\section{Asymptotics for the minimum dispair method}
\label{section:biggerpara}

For a `home model' $f(y,\theta)$, inside an `envelope model'
$g(y,\theta,\gamma)$, of dimensions respectively $p$
and $p+q$, our two-stage estimation scheme is as follows. 
There is a null value $\gamma_0$ such that the wider
model reduces to the home model, with $g(y,\theta,\gamma_0)=f(y,\theta)$. 
First we fit the wider model using ML, yielding 
$g(y,\tilda\theta,\tilda\gamma)$. Then, for the given 
motor function $B(\rho)$, strictly convex and with $B(1)=0$,   
we compute $\hatt\theta$ by minimising (\ref{eq:thisisit}). 
It is also a solution to $H_n(\theta)=0$ of (\ref{eq:Hntheta}),
with $A(\rho)=\rho B'(\rho)-B(\rho)$ the RAF 
associated with $B(\cdot)$. 
In this section we sort out the large-sample behaviour 
of such estimators. 

\subsection{Minimum dispair under model conditions.} 

Our first important result is as follows. 

\begin{theorem}
\label{theorem:theorem1} 
Assume that the home model holds true, with density 
$f(y,\theta_0)$, which is then also equal to $g(y,\theta_0,\gamma_0)$.
Under mild regularity conditions, the minimum dispair method
attains full efficiency at the model, in that 
$\rootn(\hatt\theta-\theta_0)\arr_d\N_p(0,J(\theta_0)^{-1})$. 
\end{theorem} 

{\it Proof.} 
Consider the score functions of this wider model,
evaluated at the narrow model: 
\beqn 
U(y)&=&\dell\log f(y,\theta_0,\gamma_0)/\dell\theta, \\
V(y)&=&\dell\log f(y,\theta_0,\gamma_0)/\dell\gamma. 
\eeqn 
In particular, the $U(y)$ is the same as $u(y,\theta_0)$. 
We need the joint variance matrix
of the score functions, at the model, with inverse, 
of sizes $(p+q)\times(p+q)$, 
notated in block notation as follows: 
\beqn 
J_\wide=\begin{pmatrix} J_{00} &J_{01} \\ J_{10} &J_{11}\end{pmatrix},
\qquad 
J_\wide^{-1}=\begin{pmatrix} J^{00} &J^{01} \\ J^{10} &J^{11}\end{pmatrix}. 
\eeqn 
From the central limit theorem, 
\beqn
\begin{pmatrix} \rootn\bar U_n \\ \rootn V_n \\ \end{pmatrix}
   ={1\over \rootn}\sumin \begin{pmatrix} U(Y_i) \\ V(Y_i) \\ \end{pmatrix}
   \arr_d\begin{pmatrix} U' \\ V' \\ \end{pmatrix}
   \sim\N_{p+q}(0,J_\wide). 
\eeqn 
Also, under traditional regularity conditions, 
\beq
\label{eq:SandT}
\begin{pmatrix}
\rootn(\tilda\theta-\theta_0) \\
\rootn(\tilda\gamma-\gamma_0) \\
\end{pmatrix}
\arr_d \begin{pmatrix} S \\ T \\ \end{pmatrix}
   =J_\wide^{-1} \begin{pmatrix} U' \\ V' \\ \end{pmatrix}
   \sim\N_{p+q}(0,J_\wide^{-1}). 
\eeq 

At the true position $\theta_0$, with Taylor expansion, 
\beqn
H_n(\theta_0)
&=&\int\Bigl[A(1)+A'(1)
   \Bigl\{{g(y,\tilda\theta,\tilda\gamma)\over f(y,\theta_0)}-1\Bigr\}
+\half A''(1)
   \Bigl\{{g(y,\tilda\theta,\tilda\gamma)\over f(y,\theta_0}-1\Bigr\}^2\Bigr] 
   f(y,\theta_0)u(y,\theta_0)\,\dd y  
\eeqn 
which with the delta method leads to 
\beqn 
\rootn H_n(\theta_0)
&=&A'(1)\rootn\int \{g(y,\tilda\theta,\tilda\gamma)-g(y,\theta_0,\gamma_0)\}
   u(y,\theta_0)\,\dd y+o_\pr(1) \\
&\arr_d& A'(1)\int g(y,\theta_0,\gamma_0)\{U(y)^\tr S+V(y)^\tr T\}U(y)\,\dd y. 
\eeqn 
This limit may also be expressed as 
$$A'(1)(J_{00}S+J_{01}T)=A'(1) U'\sim A'(1)\,\N_p(0,J_{00}). $$

The usual Taylor expansion argument uses 
$$0=\rootn H_n(\hatt\theta)=\rootn H_n(\theta_0)
   +\rootn H_n^*(\theta_0)(\hatt\theta-\theta_0)+o_\pr(1) $$
to infer 
$$\rootn(\hatt\theta-\theta_0)
   =-H_n^*(\theta_0)^{-1}\rootn H_n(\theta_0)+o_\pr(1), $$
where $H_n^*(\theta)$ is the $p\times p$ matrix 
of derivatives of $H_n(\theta)$ w.r.t.~$\theta$. From 
$$H_n(\theta)=\int A\Bigl({\tilda g\over f_\theta}\Bigr)
   f_\theta u_\theta \,\dd y $$
follows 
$$H_n^*(\theta)=-\int A'\Bigl({\tilda g\over f_\theta}\Bigr)
   {\tilda g\over f_\theta^2}f_\theta^2 u_\theta u_\theta^\tr\,\dd y 
   +\int A\Bigl({\tilda g\over f_\theta}\Bigr) 
   (f_\theta u_\theta u_\theta^\tr + f_\theta i_\theta)\,\dd y. $$
Since $g(y,\tilda\theta,\tilda\gamma)$ tends to $f(y,\theta_0)$,
an application of the Lebesque dominated convergence criterion
leads to $H_n^*(\theta_0)\arr_\pr -A'(1)J_{00}$. 
We conclude that 
\beq
\label{eq:fineresultA}
\rootn(\hatt\theta-\theta_0)\arr_d 
   J_{00}^{-1}\,\N_p(0,J_{00})=\N_p(0,J_{00}^{-1}).
\eeq 
At the model, therefore, the  big-parametric 
minimum disparity estimator is equivalent to the ML
estimator, and efficient. It is noteworthy that 
this holds, regardless of this wider enveloping 
parametric model. 
\newsquare

\subsection{How big is the attained distance?} 

Here we examine the attained distance,
which in general minimum dispair terms is 
\beqn
D_n=d(\tilda g,f(\cdot,\hatt\theta)) 
   =\int B\Bigl({\tilda g(y)\over f(y,\hatt\theta)}\Bigr)
   f(y,\hatt\theta)\,\dd y, 
\eeqn 
which should become big outside model conditions,
but stay with bounds if the $f(y,\theta)$ model is correct. 

\begin{theorem}
\label{theorem:theorem2}
In the wider-parametric minimum disparity case,
with $\tilda g(y)=g(y,\tilda\theta,\tilda\gamma)$ estimated
via ML, with $\gamma$ of dimension $q$, we have 
\beqn
D_n=\int B\Bigl({g(y,\tilda\theta,\tilda\gamma)
  \over f(y,\hatt\theta)}\Bigr)f(y,\hatt\theta)\,\dd y,
\eeqn 
and under the home model conditions, i.e.~$\gamma_\true=\gamma_0$,
$nD_n\arr_d \half B''(1)\chi^2_q$. 
\end{theorem} 
  
{\it Proof.} 
Taylor expanding the $B(\cdot)$ around 1, we have 
\beqn 
D_n
&=&\int \Bigl[B(1)+B'(1)\Bigl\{{\tilda g(y)\over f(y,\hatt\theta)}-1\Bigr\}
   +\half B''(1)\Bigl\{{\tilda g(y)\over f(y,\hatt\theta)}-1\Bigr\}^2\Bigr] 
   f(y,\hatt\theta)\,\dd y + o_\pr(1)\\
&=&\half B''(1)\int {\{\tilda g(y)-f(y,\hatt\theta)\}^2 
   \over f(y,\hatt\theta)}\,\dd y + o_\pr(1).   
\eeqn 
Here, when data are generated from the $f(y,\theta_0)$ model,  
\beqn
\rootn\{g(y,\tilda\theta,\tilda\gamma)-g(y,\hatt\theta,\gamma_0)\}
   &=&f_0(y) \{U(y)^\tr\rootn(\tilda\theta-\hatt\theta)
   +V(y)^\tr\rootn(\tilda\gamma-\gamma_0)\}+o_\pr(1) \\
&\arr_d& f_0(y)\{U(y)^\tr(S-J_{00}^{-1}U')+V(y)^\tr T\},
\eeqn 
where $f_0(y)=g(y,\theta_0,\gamma_0)$, and with notation
from the previous theorem and its proof. 
From arguments above it follows that 
\beqn
nD_n\arr_d \half B''(1)\Lambda,
\eeqn 
where $\Lambda$ is the limit in distribution of 
\beqn
\Lambda_n= 
   n\int {\{g(y,\tilda\theta,\tilda\gamma)-g(y,\hatt\theta,\gamma_0)\}^2
    \over g(y,\hatt\theta,\gamma_0)}\,\dd y.
\eeqn
Writing $K=S-J_{00}^{-1}U'=(J^{00}-J_{00}^{-1})U'+J^{01}V'$, 
alongside $T=J^{10}U'+J^{11}V'$, we have 
\beqn
\Lambda&=&\int f_0(y)\{U(y)^\tr K+V(y)^\tr T\}^2\,\dd y \\
  &=&\int f_0(y)\,\Tr \bigl\{U(y)U(y)^\tr KK^\tr 
   +V(y)V(y)^\tr TT^\tr + 2\,V(y)U(y)^\tr KT^\tr\bigr\}\,\dd y \\ 
   &=&\Tr(J_{00}KK^\tr + J_{11}TT^\tr + 2\,J_{10}KT^\tr) \\
   &=&K^\tr J_{00}K+T^\tr J_{11}T+2\,T^\tr J_{10}K.  
\eeqn   

Note that in the diagonal case, with $J_{10}=0$, 
corresponding to parameter orthogonality of $\tilda\theta$
and $\tilda\gamma$ in the wider model, 
we have $K=0$, and $\Lambda=(V')J_{11}^{-1}V'\sim\chi^2_q$. 
It turns out that $\Lambda\sim\chi^2_q$ also outside
that condition. To demonstrate this, 
transform from $(U',V')\sim\N_{p+q}(0,J)$ to two
independent variables, as follows: 
\beqn
\begin{pmatrix}
U' \\ W 
\end{pmatrix}
= 
\begin{pmatrix}
U' \\ V'-J_{10}J_{00}^{-1}U'  
\end{pmatrix}
   \sim\N_{p+q}(0,
   \begin{pmatrix} J_{00} &0 \\ 0 &J_{11}-J_{10}J_{00}^{-1}J_{01}
   \end{pmatrix}). 
\eeqn 
We now express $K$ and $T$ above in terms of 
$(U',W)$: 
\beqn
K&=&(J^{00}-J_{00}^{-1})U'+J^{01}(W+J_{10}J_{00}^{-1}U')
   =(J^{00}-J_{00}^{-1}+J^{01}J_{10}J_{00}^{-1})U'+J^{01}W, \\
T&=&J^{10}U'+J^{11}(W+J_{10}J_{00}^{-1}U')
   =(J^{10}+J^{11}J_{10}J_{00}^{-1})U'+J^{11}W. 
\eeqn 

To round off the necessary arguments, we use the
matrix identities 
\beqn
J^{00}-J_{00}^{-1}+J^{01}J_{10}J_{00}^{-1}=0, \quad 
J^{10}+J^{11}J_{10}J_{00}^{-1}=0. 
\eeqn
For these and similar helpful identities, 
see \cite[Section 5.4]{ClaeskensHjort08}. 
They lead indeed to the simplification 
$$\Lambda=W^\tr(J^{10}J_{00}J^{01}
   +J^{11}J_{11}J^{11}+2\,J^{11}J_{10}J^{01})W. $$
But 
$$J^{10}J_{00}J^{01}+J^{11}J_{11}J^{11}+2\,J^{11}J_{10}J^{01}
   =(J_{11}-J_{10}J_{00}^{-1}J_{01})^{-1}. $$
Hence 
$$\Lambda=W^\tr(J_{11}-J_{10}J_{00}^{-1}J_{01})^{-1}W, $$
which is a $\chi^2_q$, as claimed. 
\newsquare 

To illustrate, consider the speed of light data analysis
related to Figure \ref{figure:fig11}, with the $B(\rho)=1-\rho^{1/2}$
associated with the minimum Hellinger method,
and with the four-parameter extended normal model
worked with there. Here $B''(1)=1/4$, so $8n D_n$ is close to
a $\chi^2_2$ under the null hypothesis that the two-parameter
normal is correct. One finds $D_n=0.0232$
and a very significantly low p-value of 0.0022.
A byproduct of the minimum dispair method, along with
the crucially improved parameter estimates, is hence
that the normal model is not adequate for the dataset. 


\subsection{Minimum dispair behaviour outside
  the parametric model.}

Assume data arise as i.i.d.~from the wider parametric
model $g(y,\theta_\true,\gamma_\true)$. Theorem \ref{theorem:theorem1}
above establishes the limit distribution under home model
conditions, i.e.~when $\gamma_\true=\gamma_0$, and then
with $\theta_0=\theta_\true$ the parameter $\hatt\theta$
is aiming at and consistent for. Outside the model,
i.e.~when $\gamma_\true\not=\gamma_0$, there is
under regularity conditions a well-defined
least false parameter $\theta_0^*$, 
minimising (\ref{eq:leastfalse}).

Arguments above may be extended to prove that
there is convergence $\rootn(\hatt\theta-\theta_0^*)$
to a zero-mean normal distribution $\N_p(0,\Sigma)$.
Finding an exact formula for $\Sigma$ is possible
but rather messy, involving
(i) a sandwich matrix of the form $J^{-1}KJ^{-1}$,
in lieu of the $J_\wide^{-1}$, in (\ref{eq:SandT}); and
(ii) a more involved 2nd order Taylor expansion
for $H_n(\theta_0)$ in the simpler proof above.
We refrain from giving all details here, and advocate
instead using bootstrapping to get hold of a consistent
estimator $\hatt\Sigma$, allowing then standard inferences
to be made. Both nonparametric and parametric bootstrapping
may be used here, in the latter case bootstrap sampling
$y_1^*,\ldots,y_n^*$ from the estimated $g(y,\tilda\theta,\tilda\gamma)$.

\section{Minimum dispair estimation for regression models} 
\label{section:regression} 

Consider a regression setup, with independent 
observations $(x_i,y_i)$ for $i=1,\ldots,n$, 
where a suitable parametric model 
$f_\theta(y_i\midd x_i)=f(y_i\midd x_i,\theta)$ 
is put to work. Allow notation $g(y_i\midd x_i)$ to 
denote an envisaged real data generating density 
for $y_i$, given $x_i$. A class of distance functions 
to consider, from the true mechanism to its approximation, 
is then those of the form 
\beq
\label{eq:regressionsetup} 
d_n({\rm truth},{\rm model}_\theta)
   =n^{-1}\sumin \int B\Bigl({g(y\midd x_i)\over f_\theta(y\midd x_i)}\Bigr)
   f(y\midd x_i)\,\dd y, 
\eeq    
with the $B(\rho)$ again a convex twice differentiable 
function with $B(1)=0$. 
With $B(\rho)=-\rho\log\rho$, for example, the above becomes 
\beqn
n^{-1}\sumin \int \Bigl\{{g(y\midd x_i)\over f_\theta(y\midd x_i)}
   \log {g(y\midd x_i)\over f_\theta(y\midd x_i)}\Bigr\}
   f_\theta(y\midd x_i)\,\dd y 
=n^{-1}\sumin\KL(g(\cdot\midd x_i),f_\theta(\cdot\midd x_i)), 
\eeqn 
in terms of the Kullback--Leibler divergence, which
we know is closely linked to ML.

As a natural extension of previous arguments 
and methods is now to first come up with 
first-stage estimates $\tilda g(y\midd x_i)$, 
i.e.~as in one such for each $x_i$. 
for these underlying conditional densities, 
and then define the minimum dispair 
regression parameter estimator $\hatt\theta$ as the minimiser
of the criterion function 
\beq
\label{eq:regressionestimator} 
d_n({\rm estimated\ truth},{\rm model}_\theta)
   =n^{-1}\sumin \int 
   B\Bigl({\tilda g(y\midd x_i)\over f_\theta(y\midd x_i)}\Bigr)
   f_\theta(y\midd x_i)\,\dd y.  
\eeq    
For the $B(\rho)=-\rho\log\rho$ case just considered,
this amounts to maximising 
\beqn
\ell_n^*(\theta)
   =n^{-1}\sumin \int\tilda g(y\midd x_i)\log f_\theta(y\midd x_i)\,\dd y,
\eeqn  
which might be characterised as a smoothed 
log-likelihood function for the $f_\theta$ model. 
The special and simple case where $\tilda g(\cdots\midd x_i)$ 
is set to a unit point mass as the observed position $y_i$,
associated with $x_i$, then yields ordinary ML.

In the spirit of earlier sections our suggestion
is to use a wider parametric model as this first-stage
operation, say 
$\tilda g(y\midd x_i)=g(y\midd x_i,\tilda\theta,\tilda\gamma)$.
Here $g(y\midd x_i,\theta,\gamma)$ is a parametric extension
of the home model $f(y\midd x,\theta)$, involving 
a $q$-dimensional $\gamma=(\gamma_1,\ldots,\gamma_q)$,
and then being estimated to $g(y\midd x_i,\tilda\theta,\tilda\gamma)$
via ML. 
The home model should corresponds to setting $\gamma$
equal to a suitable null value $\gamma_0$, 
i.e.~$g(y\midd x,\theta,\gamma_0)=f(y\midd x_i,\theta)$. 
Examples include the use of extra covariates,
like interactions, or an extension of the error 
structure assumed for the home model. 
After having set up and then estimated such a wider 
enveloping parametric model, the final estimator 
$\hatt\theta$ in the home model is the minimiser of
\beq
\label{eq:Hnregression}
H_n(\theta)=n^{-1}
   \sumin\int B\Bigl({g(y\midd x_i,\tilda\theta,\tilda\gamma)
   \over f(y\midd x_i,\theta)}\Bigr)
   f(y\midd x_i,\theta)\,\dd y. 
\eeq
This gives also rise to the attained minimum distance
\beqn
D_n=H_n(\hatt\theta)
   =d_n({\rm estimated\ truth},{\rm model}_{\hatt\theta})
   =n^{-1}\sumin\int
B\Bigl({g(y\midd x_i,\tilda\theta,\tilda\gamma)
   \over f(y\midd x_i,\hatt\theta)}\Bigr)
   f(y\midd x_i,\hatt\theta)\,\dd y. 
\eeqn 

A convenient special case is again the $B(\rho)=1-\rho^{1/2}$
associated with the minimum Hellinger method, which here
amounts to maximising
\beqn
\He_n(\theta)=n^{-1}\sumin
  \int \{ g(y_i\midd x_i,\tilda\theta,\tilda\gamma)
   f(y_i\midd x_i,\theta)\}^{1/2}\,\dd y
\eeqn
over the $\theta$, for the pre-computed $(\tilda\theta,\tilda\gamma)$.    

Theory from Section \ref{section:biggerpara} may now be
extended to provide versions of
Theorems \ref{theorem:theorem1}--\ref{theorem:theorems2}.
In particular, under model conditions, the wider-model
minimum dispair estimator suffers no loss of efficiency
compared to the ML-at-the-model method;
also, $nD_n\arr_d \half B''(1)\chi^2_q$. 

To illustrate these general minimum dispair methods,
consider normal models. 
Some algebraic patience establishes a formula for the integral of
$(f_1f_2)^{1/2}$, for two normal densities, 
\beqn
I=\int \{f(y,\xi_1,\sigma_1)f(y,\xi_2,\sigma_2)\}^{1/2}\,\dd y
= \Bigl({2\sigma_1\sigma_2\over \sigma_1^1+\sigma_2^2}\Bigr)^{1/2}
\exp\Bigl\{-\quart {(\xi_2-\xi_1)^2\over \sigma_1^2+\sigma_2^2}\Bigr\}.  
\eeqn 
This can now be used to simplify constructions of
minimum Hellinger distance estimators, for normal models.

We spell out two versions, aiming to robustify inference
for the classic linear normal regression model,
with independent observations 
$y_i\sim\N(x_i^\tr\beta,\sigma^2)$, for covariate vectors $x_i$
of length say $p$. The ordinary least squares estimator
is $\hatt\beta_\ols=\Sigma_n^{-1}\,n^{-1}\sumin x_iy_i$,
where the $p\times p$ matrix $\Sigma_n^{-1}=n^{-1}\sumin x_ix_i^\tr$
is assumed to have full rank. The consequent variance estimator
is $\hatt\sigma_\ols^2=n^{-1}\sumin(y_i-x_i^\tr\hatt\beta_\ols)^2$. 

\begin{figure}[h]
\centering
\includegraphics[scale=0.6]{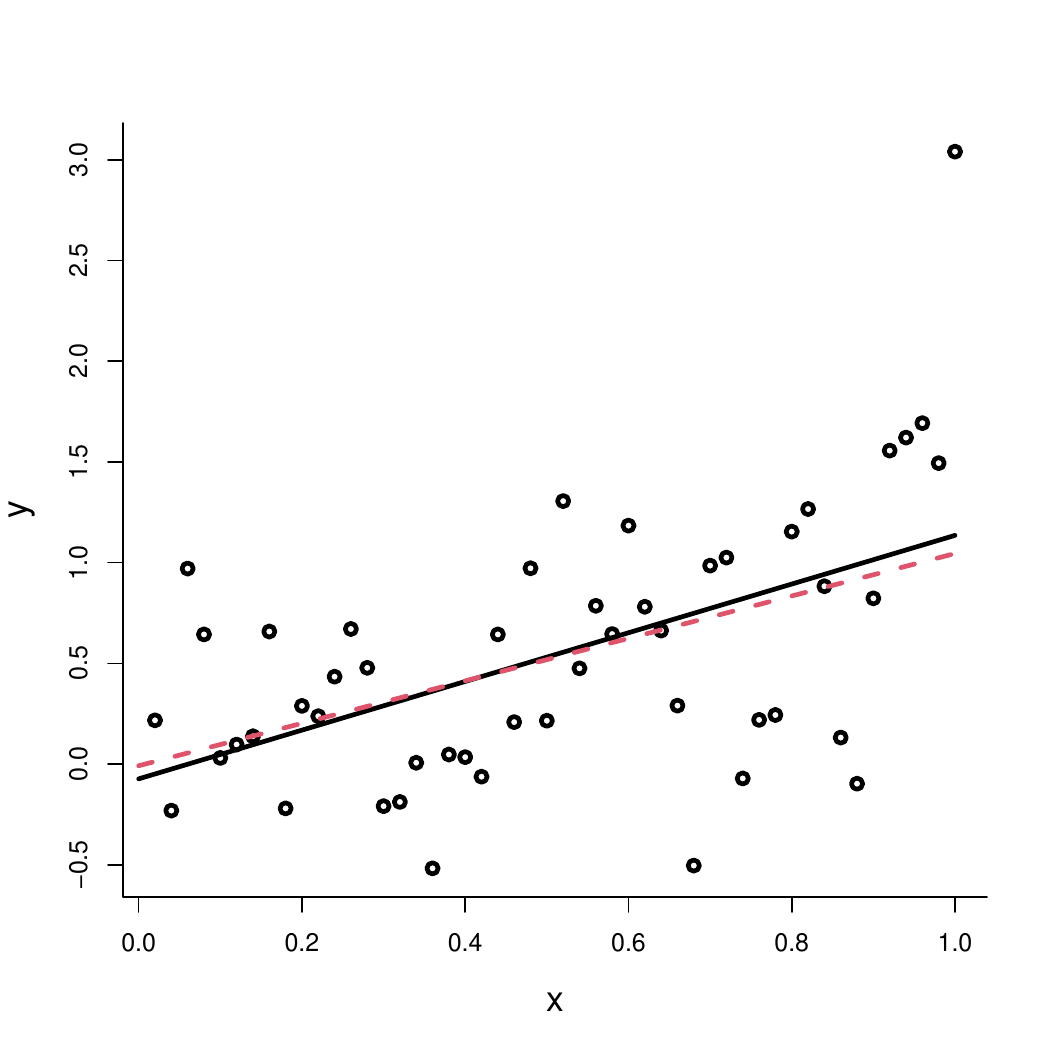}
\caption{Plot of $n=50$ simulated point pairs $(x_i,y_i)$,
  with no.~50 being an outlier.
  Black full line: the ordinary least squares regression line;
  red slanted line: the repaired minimum Hellinger dispair line,
  closer to the true line.}
\label{figure:fig12}
\end{figure}

Version (i) envelopes this model in a wider regression model
$Y_i\sim\N(x_i^\tr\beta+z_i^\tr\gamma,\sigma^2)$,
with further covariates $z_i$, of length $q$. Then
computing the robust Hellinger minimum Hellinger dispair estimator
consists in first finding the ordinary least squares estimators
$(\tilda\beta_\ols,\tilda\gamma_\ols)$, in this wider model,
along with
$\tilda\sigma_\ols^2=n^{-1}\sumin (y_i-x_i^\tr\tilda\beta-z_i^\tr\tilda\gamma)^2$,
followed by the maximisation of the Hellinger score 
\beqn
\He_n(\beta,\sigma)
&=&n^{-1}\sumin \int
\Bigl[ {1\over \tilda\sigma_\ols}
  \exp\Bigl\{-\half{1\over \tilda\sigma_\ols^2}
  (y_i-x_i^\tr\tilda\beta_\ols-z_i^\tr\tilda\gamma_\ols)^2\Bigr\}
  {1\over \sigma}\exp\Bigl\{-\half{1\over \sigma^2}
  (y_i-x_i^\tr\beta)^2\Bigr\} \Bigr]^{1/2}\,\dd y \\
&=& n^{-1}\sumin
\Bigl( {2\tilda\sigma_\ols\,\sigma
     \over \tilda\sigma_\ols^2+\sigma^2}\Bigr)^{1/2}
  \exp\Bigl\{-\quart
      { (x_i^\tr\tilda\beta_\ols+z_i^\tr\tilda\gamma_\ols-x_i^\tr\beta)^2
        \over \tilda\sigma_\ols^2+\sigma^2} \Bigr\}
\eeqn 
over all $(\beta,\sigma)$. This gives a robustification
of the least squares estimators $(\hatt\beta_\ols,\hatt\gamma_\ols)$,
but retaining large-sample efficiency if the start model
is correct, i.e.~$\gamma=0$.

Version (ii) uses the linear structure $x_i^\tr\beta+z_i^\tr\gamma$,
for some extra covariate $z_i$ of length $q$,
and then adds on variance heterogenity, with
$\sigma_i=\sigma\exp(w_i^\tr\delta)$, for appropriate extra
covariates $w_i$, of length $r$, perhaps a subset of the $x_i$; 
for convenience of both interpretation and numerics
normalised to have average $\bar w=n^{-1}\sumin w_i=0$. 
The minimum dispair robustification scheme consists in
first computing ML estimators $(\tilda\beta,\tilda\gamma,\tilda\delta)$
in this extended model, of dimension $p+1+q+r$,
using the log-likelihood
\beqn
\ell_n(\beta,\sigma,\gamma,\delta)
=\sumin \Bigl[-\log\sigma-w_i^\tr\delta
  -\half{ (y_i-x_i^\tr\beta-z_i^\tr\gamma)^2
    \over \sigma^2\exp(2w_i^\tr\delta)} \Bigr].  
\eeqn 
The minimum dispair estimators $(\hatt\beta,\hatt\sigma)$
are then found as the maximisers of
\beqn
\He_n(\beta,\sigma)
=n^{-1}\sumin
\Bigl( {2\tilda\sigma_i\,\sigma
     \over \tilda\sigma_i^2+\sigma^2}\Bigr)^{1/2}
  \exp\Bigl\{-\quart
      { (x_i^\tr\tilda\beta + z_i^\tr\tilda\gamma- x_i^\tr\beta)^2
        \over \tilda\sigma_i^2+\sigma^2} \Bigr\}, 
\eeqn 
where $\tilda\sigma_i=\tilda\sigma\exp(w_i^\tr\tilda\delta)$. 

For illustration, see Figure \ref{figure:fig12},
with $n=50$ pairs $(x_i,y_i)$, simulated from linear regression
with $\beta_0+\beta_1x=0+1\,x$ but with growing variances,
$\sigma_i=\sigma\exp(\delta_0 w_i)$,
with $(\sigma_\true,\delta_\true)=(0.50,1.00)$
and $w_i=x_i-\bar x$, and where datapoint $y_n$ is made an outlier.
Ordinary least squares is in trouble, both because of the
planted outlier and since the variances are increasing,
whereas the minimum dispair regression method repairs and amends,
with the estimated regression line close to the truth;
see the little table. 

\begin{small}
\begin{verbatim}
 beta0    beta1   sigma0
 0.000    1.000   0.500  true
-0.073    1.209   0.559  ordinary least squares 
 0.375   -1.335   0.482  wide model 
-0.008    1.054   0.500  minimum dispair Hellinger 
\end{verbatim}
\end{small} 




\section{Concluding remarks} 
\label{section:concluding} 

In this article I have provided the basis for a wider-parametric model
approach to minimum disparity estimators and accompanying robust
statistical inference. The minimum dispair scheme,
for inference in some $p$-dimensional home model, consists in
(i) choosing a suitable wider $(p+q)$-parametric model around
the home model;
(ii) fitting that wider model via ML; and
(iii) estimating the home model parameters via
minimum dispair, minimising $d=\int B(\tilda g/f_\theta)f_\theta\,\dd y$,
with the $B(\cdot)$ chosen to be convex with $B(1)=0$.
For choices of such $B(\cdot)$, including minimum Hellinger
and minimum H\"older, the resulting estimators are seen
to be more robust than the usual ML method for the home model,
though retaining full large-sample efficiency there.
A few comments are as follows, some pointing to further research work. 

\begin{remark}{Other density estimators for the
    basic minimum dispair estimators.}
\label{remark:remark1}   
{{\rm 
As pointed to in the introduction, there is a growing
literature on the class of estimators defined in 
(\ref{eq:basicgeneral}), starting with \citet{Beran77},
later extended in \citet{BasuLindsay94}, \citet{KBasu15}.
The nonparametric ingredient $\tilda g(y)$ used
in this literature appears to have been limited to
the classic kernel density estimator, with restrictions
on the bandwidths, etc. 
The literature is unnecessarily slim or 
absent when it comes to the possible use 
of other nonparametric density estimators,
like those of \citet{HjortGlad95}, \citet{HjortJones96}, 
growing expansion estimators, etc. 
The \citet{HjortGlad95} method should be attractive 
in such a context, as the density estimator 
$\tilda g(y)=f(y,\tilda\theta)\tilda r(y)$ 
utilises the parametric home model itself to produce
a good start, via ML, leading to the recipe of minimising 
\beqn
\int B\Bigl({f(y,\tilda\theta)\over f(y,\theta)}\tilda r(y)\Bigr)
   f(y,\theta)\,\dd y.  
\eeqn
The nonparametric correction term here takes the form
\beqn
\tilda r(y)=n^{-1}\sumin h^{-1}K(h^{-1}(y_i-y))/f(y_i,\tilda\theta);
\eeqn 
see also \citet{MossTveten19}. 
If the model works well, the nonparametric correction 
curve $\tilda r(y)$ will not be far from 1, and the 
final estimator $\hatt\theta$ for the home model will be close 
to the ML estimator $\tilda\theta$. 
Such generalisations of the minimum disparity
schemes will be pursued in other work. \newsquare}}
\end{remark} 

\begin{remark}{The BHHJ density power divergence methods.}
\label{remark:remark2}   
{{\rm
There are several methods in the literature along the lines
of robustifying the likelihood, though at the expense of
perhaps a small loss in efficiency at the model;
see \citet{BHHJ98}, \citet{JHHB01}, \citet*{Basuetal11, Basuetal26},
\citet[Ch.~6]{HjortStoltenberg27}. 
The new feature here is that the minimum dispair methods,
with wider parametric models followed by the use of e.g.~minimum
Hellinger or minimum H\"older, are robust too, without this
loss of efficiency at the home model. 
In this paper I do not go into precise statements to quantify
in which ways and to what extent the minimum dispair
methods achieve robustness, but such work may be pursued
via corresponding definitions and results in \citet{Beran77}. 
\newsquare }}
\end{remark} 

\begin{remark}{Selecting the wider model.}
\label{remark:remark3}   
{{\rm
The minimum dispair method rests on selecting a wider $(p+q)$-parameter
model enveloping the $p$-parameter home model. Clearly this can
be done in many ways, for a given situation. Methods should
be developed for comparings such models, perhaps based on
the attained minima
\beqn
D_n=d(g(\cdot,\tilda\theta,\tilda\gamma),f(\cdot,\hatt\theta)), 
\eeqn
for which Theorem \ref{theorem:theorem2} is of relevance.
See also \citet{ClaeskensHjort08} for various aspects of
and methods for model selection in general. 
\newsquare }}
\end{remark} 

\begin{remark}{Building an {\bf R} or python package.}
\label{remark:remark4}   
{{\rm
The author has coded up the minimum dispair estimation
schemes for a few cases, from scratch, using {\bf R}.
A general {\tt minimum-dispair} package can be built,
though this is not planned by the present author. 
for a catalogue of home models, along with a corresponding
list of wider models, followed by minimisation of the
$d(g(\cdot,\tilda\theta,\tilda\gamma),f(\cdot,\theta))$ criterion.
In addition to computing the parameter estimates themselves,
say for gamma, Weibull, normal, Poisson, etc.~cases,
one should give recipes for confidence intervals and
confidence curves for the most pertinent focus parameters,
i.e.~of the type $\psi=\psi(\theta)$. The general recipes
for confidence curves $\cc(\psi)$ developed in
\citet{CLP16} can be used for this. 
\newsquare }}
\end{remark}

\begin{remark}{Multidimensional data.} 
\label{remark:remark5}   
{{\rm 
We have phrased our results and illustrations in the
one-dimensional setup, but the basic methods extend
to situations where the $y_1,\ldots,y_n$ are of dimension $r\ge2$. 
The same goes with the chief results of
Theorems \ref{theorem:theorem1} and \ref{theorem:theorem2}. 
\newsquare }}  
\end{remark} 

\section*{Acknowledgements}

I am grateful to the Norwegian Research Council for 
partial funding for the project
{\it FocuStat: Focused Statistical Inference with Complex Data}, 
which I led from January 214 to January 2019, 
and where several of our research themes have 
continued and progressed also after that project's formal end. 
I appreciate the many discussions we've had 
related to minimum distance and minimum disparity estimators,
with C\'eline Cunen, Emil Stoltenberg, and Sam-Erik Walker. 

\bibliographystyle{biometrika}
\bibliography{mindisp_bibliography.bib}

\end{document}